%% file: main.tex
\documentclass[sigconf,screen,balance=false]{acmart}

\usepackage{amsmath}
\usepackage{enumitem}
\usepackage{multirow}

\newcommand{\ie}{\emph{i.e., }}
\newcommand{\eg}{\emph{e.g., }}

\newcommand{\aka}{\emph{a.k.a. }}
\newcommand{\bhead}[1]{\par\addvspace{\smallskipamount}\noindent\textbf{#1}}
\newcommand{\red}[1]{\textcolor{red}{\textbf{#1}}}

\setcopyright{cc}
\setcctype[4.0]{by-nc-nd}
\copyrightyear{2027}
\acmYear{2027}
\acmDOI{XXXXXXX.XXXXXXX}
\acmISBN{978-x-xxxx-xxxx-x/YYYY/MM}
\acmConference[arXiv 2026]{the arXiv Preprints}{October, 2026}{Hangzhou, China.}

\DeclareRobustCommand{\BADAuthorMark}[1]{\textsuperscript{#1}}
\makeatletter
\patchcmd{\@mkbibcitation}{\authors}{\let\BADAuthorMark\@gobble\authors}{}{%
  \PackageWarningNoLine{BAD}{Could not hide author marks in the reference format}%
}

\newcommand*{\BADLicenseBadge}{%
  \IfFileExists{doclicense-CC-\ACM@cc@type-88x31.pdf}{%
    \href{\ACM@CC@Url}{\includegraphics[height=5ex]{doclicense-CC-\ACM@cc@type-88x31.pdf}}\\%
  }{}%
}
\patchcmd{\@copyrightpermission}
  {\href{\ACM@CC@Url}{\includegraphics[height=5ex]{doclicense-CC-\ACM@cc@type-88x31}}\\}
  {\BADLicenseBadge}{}{\PackageWarningNoLine{BAD}{Could not make the license badge optional}}

\g@addto@macro\@authornotes{%
  {\def\@thefnmark{\dag}\@footnotetext{Equal contribution.}}%
  {\def\@thefnmark{1}\@footnotetext{College of Computer Science and Technology, Zhejiang University.}}%
  {\def\@thefnmark{2}\@footnotetext{Alibaba International Digital Commerce Group.}}%
}
\makeatother

\begin{document}

\settopmatter{printccs=true,printacmref=true}
\title{BAD: Backtracking Autoregressive Decoding in Generative Recommendation}

\author{Zhe Li\BADAuthorMark{\dag 1}}
\affiliation{\institution{Zhejiang University}\city{Hangzhou}\country{China}}
\email{zheli03@zju.edu.cn}

\author{Weiqin Yang\BADAuthorMark{\dag 1}}
\affiliation{\institution{Zhejiang University}\city{Hangzhou}\country{China}}
\email{tinysnow@zju.edu.cn}

\author{Bohao Wang\BADAuthorMark{\dag 1}}
\affiliation{\institution{Zhejiang University}\city{Hangzhou}\country{China}}
\email{bohao.wang@zju.edu.cn}

\author{Haibo Xing\BADAuthorMark{2}}
\affiliation{\institution{Alibaba Group}\city{Hangzhou}\country{China}}
\email{xinghaibo.xhb@alibaba-inc.com}

\author{Tongya Zheng}
\affiliation{\institution{Hangzhou City University}\city{Hangzhou}\country{China}}
\email{doujiang\_zheng@163.com}

\author{Zulong Chen\BADAuthorMark{2}}
\affiliation{\institution{Alibaba Group}\city{Hangzhou}\country{China}}
\email{zulong.czl@alibaba-inc.com}

\author{Can Wang\BADAuthorMark{1}}
\affiliation{\institution{Zhejiang University}\city{Hangzhou}\country{China}}
\email{wcan@zju.edu.cn}

\author{Jiawei Chen\BADAuthorMark{1}}
\affiliation{\institution{Zhejiang University}\city{Hangzhou}\country{China}}
\email{sleepyhunt@zju.edu.cn}

\renewcommand{\shortauthors}{Zhe Li et al.}

\input{sections/abstract}


\maketitle

\input{sections/introduction}
\input{sections/preliminaries}
\input{sections/method}

\input{sections/experiment}
\input{sections/related-work}
\input{sections/conclusion}

\bibliographystyle{ACM-Reference-Format}
\bibliography{main}

\appendix
\input{sections/appendix}

\end{document}

%% file: sections/abstract.tex
\begin{abstract}
Generative recommendation (GR) represents each item as a sequence of discrete tokens and autoregressively generates the target item token by token. However, because standard autoregressive decoding is strictly forward-only, once an incorrect token is selected, the generation is irreversibly trapped in an erroneous branch, rendering the target item permanently unreachable. Notably, our empirical analysis reveals that over 80\% of samples already go astray at the first token. While equipping decoding with a backtracking mechanism to step back from erroneous tokens is an intuitive remedy, realizing it in GR faces two primary challenges: backtracking probabilities are non-trivial to estimate, and explicit trial-and-error simulation incurs prohibitive latency while being incompatible with existing decoding strategies. To overcome these challenges, we propose \textbf{BAD} (\underline{\textbf{B}}acktracking \underline{\textbf{A}}utoregressive \underline{\textbf{D}}ecoding), a plug-and-play and inference-efficient decoding framework. First, BAD freezes the pretrained backbone and attaches a lightweight backtracking head with $p$-aware reweighting to accurately estimate backtracking probabilities for high-forward-probability erroneous tokens. Second, BAD introduces implicit backtracking by modeling the step-wise backtracking process as a Markov chain and deriving a backtracking-aware forward probability from its closed-form stationary distribution, thereby avoiding sequential simulation while remaining fully compatible with standard decoding strategies such as beam search. Extensive offline evaluations across four datasets and three GR backbones demonstrate that BAD outperforms state-of-the-art baselines by an average of 4.44\% with marginal overhead, and online A/B tests on a large-scale industrial platform confirm significant gains in key business metrics.
\end{abstract}

%% file: sections/introduction.tex
\section{Introduction}

Motivated by recent advances in generative AI~\cite{vaswani2017attention, yang2025qwen3}, generative recommendation (GR)~\cite{rajput2023recommender, wang2024learnable, deng2025onerec} has emerged as a promising paradigm. Instead of scoring and ranking candidates like traditional models~\cite{kang2018self, zhai2024actions}, GR directly generates the target item in an autoregressive manner. Specifically, GR first tokenizes each item into a sequence of discrete tokens (\aka semantic ID or SID) via coarse-to-fine semantic quantization, and then employs a generative model to autoregressively predict the next item's SID conditioned on the user's historical interaction SIDs. By decomposing item prediction into token-level generation, this paradigm facilitates fine-grained decision-making for modeling complex user interests~\cite{wei2026cofirec} and enables highly scalable recommendation over large item sets~\cite{zhou2025onerec}.

\begin{figure}[t]
\centering
\includegraphics[width=0.85\columnwidth]{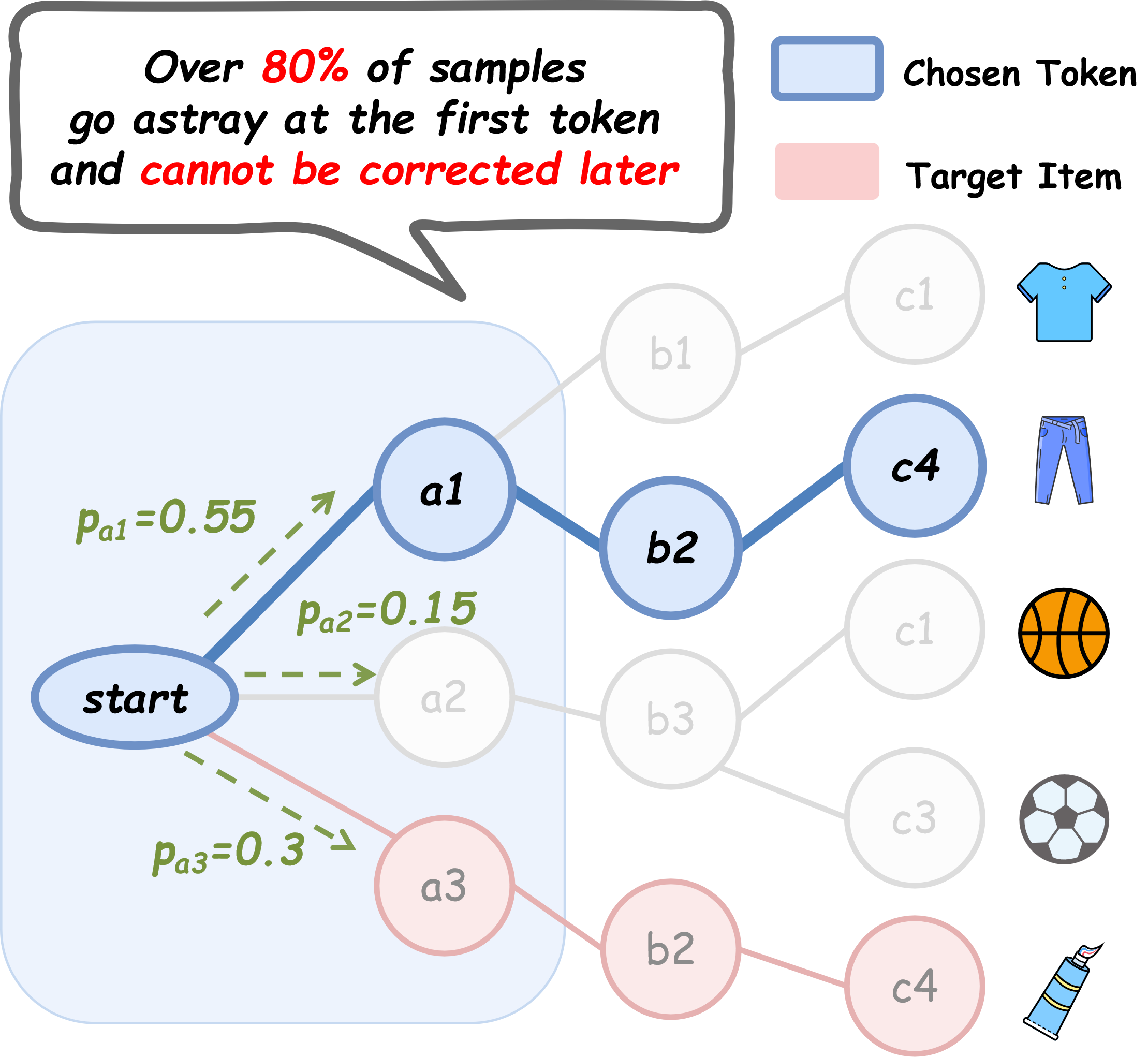}
\caption{Illustration of an early decoding error in generative recommendation. The decoder selects the token with the highest forward probability at the first step, whereas the target item starts with a different token, and the error cannot be corrected later.}
\label{fig:intro}
\end{figure}

Despite its promise, GR is hindered by a critical limitation in its autoregressive decoding: the selection of each token is strictly conditioned on the previously generated prefix. Consequently, if an incorrect token is selected at any step, the target positive item can no longer be retrieved based on the erroneous prefix. As illustrated in Figure~\ref{fig:intro}, once the generation enters a wrong branch at an early stage, the target item becomes permanently unreachable. Such errors are far from rare. Our empirical analysis of representative GR models (\eg TIGER~\cite{rajput2023recommender}) on the Amazon datasets~\cite{mcauley2013amateurs} reveals that over 80\% of samples already go astray at the first token, indicating that such early and irreversible errors are a dominant cause of recommendation failures.

This issue fundamentally stems from the forward-only nature of standard autoregressive decoding, \ie it progresses strictly step-by-step without allowing backtracking from erroneous branches. To break this irreversibility, an intuitive remedy is to introduce an additional verifier to double-check each generated token alongside the decoder. Specifically, if the verifier deems a selected token likely to lead to an erroneous path, the decoding process can backtrack by discarding this token and stepping back to the previous prefix to explore alternative choices. In this way, token selection no longer relies solely on the decoder's forward probability, but undergoes an explicit verification before proceeding. This design is reminiscent of the trial-and-verify paradigm in LLM reasoning~\cite{yao2023tree, zhao2026satquest}, where an extra verification mechanism is leveraged to rectify and improve sequence generation.

Although this idea is appealing, realizing such a backtracking mechanism in GR faces two primary challenges: (1) \textbf{Backtracking probabilities are non-trivial to estimate.} Unlike forward probabilities that are directly given by existing GR models, backtracking probabilities are not readily available and must be specifically learned. (2) \textbf{Explicit backtracking incurs high latency and is incompatible with standard decoding.} A straightforward implementation is to explicitly simulate the trial-and-error process at each step by repeatedly sampling and rejecting tokens until one is accepted. However, such stochastic simulation is inherently sequential, may require numerous iterations before a token is accepted, and involves a variable number of steps across different prefixes, which breaks step-wise synchronization and makes it incompatible with standard decoding strategies. Consequently, this naive realization cannot be directly integrated into existing parallel decoding pipelines and results in prohibitive inference latency (over $10\times$ slower than the base model in our experiments), rendering it impractical for latency-sensitive recommender systems.

To overcome the aforementioned challenges, we propose \textbf{BAD} (\underline{\textbf{B}}acktracking \underline{\textbf{A}}utoregressive \underline{\textbf{D}}ecoding), which realizes effective and efficient backtracking through two key designs.
\begin{itemize}[leftmargin=*, labelindent=0pt, labelsep=0.5em, topsep=2pt, itemsep=2pt, parsep=0pt, partopsep=0pt]
\item \textit{Learning Backtracking Probabilities.} To effectively estimate backtracking probabilities for identifying erroneous tokens, BAD attaches a lightweight backtracking head to a well-trained generative model. Specifically, the backtracking head and the original prediction head share the final-layer hidden states of the decoder, which already encode rich contextual and user preference representations. Their fundamental difference lies in the training objectives. While the prediction head is trained via standard cross-entropy loss over the vocabulary to maximize the forward probability of the positive token, the backtracking head is optimized with a token-wise binary cross-entropy loss. Its purpose is to determine whether a branch selected by the prediction head is likely to be erroneous, where a high backtracking probability indicates that the current token should be discarded for backtracking. Furthermore, since erroneous branches with high forward probabilities are more prone to be entered during decoding, we introduce $p$-aware reweighting into the binary cross-entropy loss to emphasize these branches. With these designs, the backtracking head can effectively identify high-forward-probability erroneous branches that the autoregressive process easily falls into, and provide reliable backtracking probabilities to guide the step-back process.
    
\item \textit{Implicit Backtracking for Efficient Inference.} To enable efficient decoding without explicit simulation, BAD introduces implicit backtracking, which formulates the step-wise trial-and-error process as a Markov chain and evaluates each token using its closed-form stationary distribution. This distribution reflects the expected probability of landing on each token over infinitely many rounds of selection and backtracking. In practical implementation, this allows BAD to formulate a backtracking-aware forward probability by combining the forward and backtracking probabilities, thereby serving as a direct surrogate for repetitive backtracking transitions. Because it merely substitutes the token scoring function while remaining fully compatible with standard decoding strategies, BAD is a plug-and-play and inference-efficient method that can be seamlessly integrated into various GR models and combined with existing decoding enhancement methods to further improve their performance.
\end{itemize}

\begin{figure*}[t]
\centering
\includegraphics[width=\textwidth]{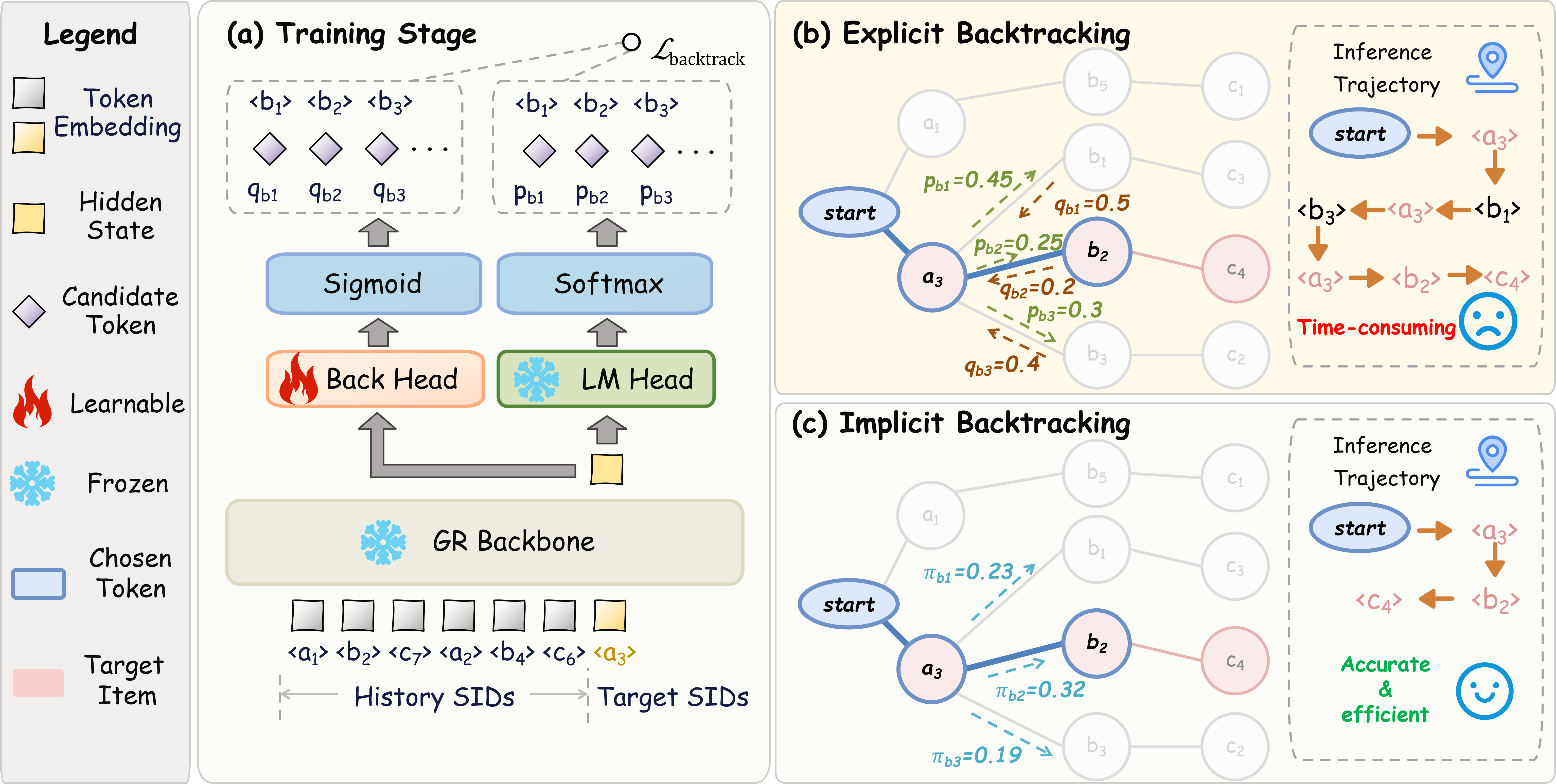}
\caption{Overview of BAD. (a) Training of BAD: a lightweight backtracking head learns backtracking probabilities to identify erroneous tokens while the generative recommendation model remains frozen. (b) Inference with explicit backtracking: the decoding process repeatedly samples tokens and backtracks until one is accepted, incurring high latency due to sequential simulation steps. (c) Inference with implicit backtracking adopted by BAD: the backtracking process is modeled as a Markov chain, and tokens are scored directly using its closed-form stationary distribution without explicit simulation.}
\label{fig:overview}
\end{figure*}

Extensive experiments on four real-world datasets across three representative GR backbones show that BAD consistently outperforms six recent decoding enhancement methods, achieving an average improvement of 4.44\% over the best-performing baselines with negligible inference overhead. Notably, BAD has been deployed on a large-scale industrial advertising recommendation platform. A five-day online A/B test shows that BAD improves advertising revenue (REV), click-through rate (CTR), and gross merchandise volume (GMV) by 1.26\%, 1.03\%, and 0.42\%, respectively.

In summary, the main contributions of this paper are as follows:
\begin{itemize}[leftmargin=*, labelindent=0pt, labelsep=0.5em, topsep=2pt, itemsep=2pt, parsep=0pt, partopsep=0pt]
\item We identify a fundamental limitation of standard autoregressive decoding in GR, where strictly prefix-conditioned forward generation prohibits recovery from wrong branches, and empirically reveal that such early and irreversible errors are a dominant cause of recommendation failures.

\item We propose BAD, a plug-and-play and inference-efficient decoding method that learns backtracking probabilities via a lightweight backtracking head with $p$-aware reweighting, and performs implicit backtracking by deriving a backtracking-aware forward probability from the closed-form stationary distribution of a Markov chain.

\item Comprehensive offline evaluations and online A/B tests on a large-scale industrial advertising platform demonstrate the superiority of BAD over state-of-the-art baselines and its significant improvements in key business metrics.
\end{itemize}

%% file: sections/preliminaries.tex
\section{Preliminaries}
\bhead{Problem Definition.}
Following prior work~\cite{kang2018self, zhai2024actions}, we focus on sequential recommendation, a setting widely adopted in real-world recommender systems. Let $\mathcal{I}$ denote the item set. Given a user's historical interaction sequence $S = [i_1, i_2, \ldots, i_L]$, where $i_\ell \in \mathcal{I}$ is the $\ell$-th interacted item, the goal is to predict the next item $i_{L+1} \in \mathcal{I}$ that the user will interact with.

\bhead{Generative Recommendation.}
\label{subsec:generative_rec}
With the rapid development of generative AI~\cite{vaswani2017attention, yang2025qwen3}, generative recommendation (GR)~\cite{rajput2023recommender, wang2024learnable, fan2026crab} has emerged as a widely studied paradigm. Instead of scoring each candidate item independently, GR formulates recommendation as a sequence generation task, which consists of two stages: item tokenization and autoregressive generation.

\begin{itemize}[leftmargin=*, labelindent=0pt, labelsep=0.5em, topsep=2pt, itemsep=2pt, parsep=0pt, partopsep=0pt]
    \item \textit{Item Tokenization.} Each item $i \in \mathcal{I}$ is represented by a sequence of $T$ discrete tokens, termed its SID, $\mathbf{x}_i = [x_1^i, x_2^i, \ldots, x_T^i]$, where $x_t^i \in \mathcal{V}$ denotes the $t$-th token and $\mathcal{V}$ is a finite token vocabulary. SIDs are typically obtained by quantizing item semantic embeddings in a coarse-to-fine manner, \eg with RQ-VAE~\cite{rajput2023recommender} or RQ-Kmeans~\cite{deng2025onerec}, where earlier tokens capture coarse-grained semantics and later tokens progressively encode finer-grained details. Unlike atomic item IDs, SIDs allow semantically similar items to share prefix tokens. As a result, the training signal from one item's interactions also benefits the prediction of the prefixes it shares with similar items, which is particularly helpful for long-tail items with sparse interactions.

    \item \textit{Autoregressive Generation.} Given the interaction sequence $S$, we first convert it into a token sequence $\mathbf{X} = [\mathbf{x}_{i_1}, \mathbf{x}_{i_2}, \ldots, \mathbf{x}_{i_L}]$ by concatenating the SIDs of its items. A generative model, typically built on the Transformer architecture~\cite{raffel2020exploring}, then decodes the SID of the next item $\mathbf{y} = [y_1, y_2, \ldots, y_T]$ autoregressively. Specifically, at each decoding step $t$, the model generates the token $y_t$ according to the predicted forward probability $p_\theta(y_t \mid \mathbf{y}_{<t}, \mathbf{X})$, where $\theta$ denotes the model parameters and $\mathbf{y}_{<t}$ denotes the previously generated prefix tokens. The probability of generating $\mathbf{y}$ thus factorizes as
    \begin{equation}
    p_\theta(\mathbf{y} \mid \mathbf{X}) = \prod_{t=1}^{T} p_\theta(y_t \mid \mathbf{y}_{<t}, \mathbf{X}),
    \label{eq:autoregressive}
    \end{equation}
    To learn the model parameters $\theta$, let $\mathbf{y}^* = \mathbf{x}_{i_{L+1}} = [y_1^*, y_2^*, \ldots, y_T^*]$ denote the ground-truth SID of the target positive item $i_{L+1}$, and let $\mathcal{D}$ denote the training set consisting of sequence pairs $(\mathbf{X}, \mathbf{y}^*)$. The generative model is trained via standard cross-entropy loss over the vocabulary $\mathcal{V}$ to maximize the forward probability of the ground-truth tokens at each step:
    \begin{equation}
    \mathcal{L}_{\text{forward}} = - \sum_{(\mathbf{X}, \mathbf{y}^*) \in \mathcal{D}} \sum_{t=1}^{T} \log p_\theta(y_t^* \mid \mathbf{y}_{<t}^*, \mathbf{X}),
    \label{eq:forward_loss}
    \end{equation}
    where $\mathbf{y}_{<t}^*$ is the ground-truth prefix before step $t$.
\end{itemize}

\bhead{Limitation of Autoregressive Decoding.} During inference, standard autoregressive decoding operates in a strictly forward-only manner, where each token decision is conditioned on the previously generated prefix. Consequently, once the model selects an incorrect token at any step, the decoding process deviates from the target positive item and enters an erroneous branch. In the absence of a backtracking mechanism, the model cannot recover from such early mistakes: all subsequent steps must continue generating conditioned on the wrong prefix, which prevents the positive item from ever being retrieved and inevitably leads to a recommendation failure. This limitation motivates us to introduce a backtracking mechanism into autoregressive decoding, allowing the model to double-check selected tokens and step back from erroneous branches.

%% file: sections/method.tex
\section{Methodology}
\label{sec:method}

\subsection{Backtracking Mechanism}
\label{subsec:overview}

\bhead{Formulation of the Backtracking Mechanism.}
As discussed in Section~\ref{subsec:generative_rec}, standard forward-only autoregressive decoding cannot recover from an erroneous branch once a wrong token is selected. To break this irreversibility, we equip each decoding step with a backtracking mechanism, allowing the decoding process to double-check a selected token and step back to the current prefix if the token is deemed erroneous.

Formally, the SIDs of all items in $\mathcal{I}$ form a prefix tree. For a prefix $\mathbf{y}_{<t}$ at decoding step $t$, let $\mathcal{C}(\mathbf{y}_{<t}) \subseteq \mathcal{V}$ denote its set of valid next tokens, \ie the tokens $v$ such that $[\mathbf{y}_{<t}, v]$ is a valid prefix of at least one item's SID. Incorporating backtracking at step $t$ involves two key probabilities for each candidate token $v \in \mathcal{C}(\mathbf{y}_{<t})$:
\begin{itemize}[leftmargin=*, labelindent=0pt, labelsep=0.5em, topsep=2pt, itemsep=2pt, parsep=0pt, partopsep=0pt]
    \item \textit{Forward probability $p_\theta(v \mid \mathbf{y}_{<t}, \mathbf{X})$}, which is directly given by the original prediction head of the generative recommendation model and represents the probability of selecting token $v$ conditioned on the prefix $\mathbf{y}_{<t}$.
    \item \textit{Backtracking probability $q_\phi([\mathbf{y}_{<t}, v], \mathbf{X})$}, which represents the probability of discarding the selected token $v$ and stepping back to the prefix $\mathbf{y}_{<t}$. Intuitively, a token that is likely to lead to an erroneous branch should be assigned a high backtracking probability, prompting the decoding process to abandon it and explore alternative tokens.
\end{itemize}
Given these two probabilities, a straightforward realization of this mechanism is explicit backtracking (Figure~\ref{fig:overview}(b)), which directly simulates the trial-and-error process on the prefix tree. Specifically, at step $t$ with prefix $\mathbf{y}_{<t}$, the model first samples a candidate token $v \in \mathcal{C}(\mathbf{y}_{<t})$ according to the forward probability $p_\theta(v \mid \mathbf{y}_{<t}, \mathbf{X})$. It then rejects $v$ and steps back to $\mathbf{y}_{<t}$ with the backtracking probability $q_\phi([\mathbf{y}_{<t}, v], \mathbf{X})$ to resample another token; otherwise, it accepts $v$ with probability $1 - q_\phi([\mathbf{y}_{<t}, v], \mathbf{X})$ and proceeds to step $t+1$.

\begin{figure}[t]
\centering
\includegraphics[width=0.95\columnwidth]{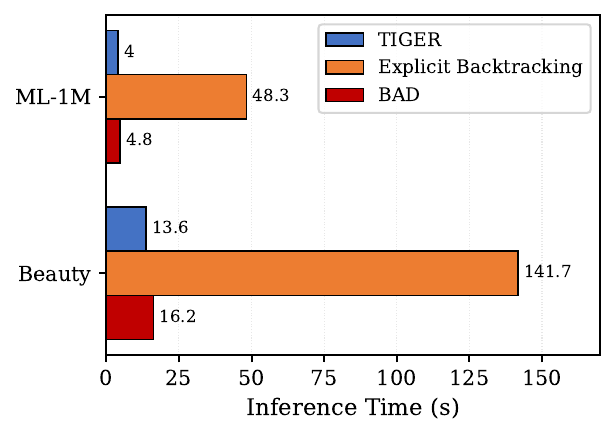}
\caption{Inference time comparison of TIGER, explicit backtracking, and BAD. ML-1M and Beauty denote the MovieLens-1M and Amazon-Beauty datasets, respectively.}
\label{fig:explicit_mc}
\end{figure}

\bhead{Two Primary Challenges.}
Although explicit backtracking is conceptually intuitive, realizing such a mechanism in generative recommendation faces two critical challenges:
\begin{itemize}[leftmargin=*, labelindent=0pt, labelsep=0.5em, topsep=2pt, itemsep=2pt, parsep=0pt, partopsep=0pt]
    \item \textit{Non-trivial estimation of backtracking probabilities.} Unlike the forward probability $p_\theta$ that is readily provided by existing GR models, the backtracking probability $q_\phi$ is unavailable and must be specifically learned to accurately distinguish erroneous branches from the correct target path.
    \item \textit{High latency and incompatibility with standard decoding.} Explicit backtracking suffers from severe computational and integration bottlenecks for two reasons. First, at each decoding step, it may require numerous sequential sampling-and-rejection iterations before a token is finally accepted, especially when erroneous tokens have high forward probabilities alongside high backtracking probabilities, which is precisely when backtracking is most needed. Second, such stochastic simulation is inherently sequential and requires a variable number of simulation steps across different prefixes. While standard decoding strategies (\eg parallel beam search) expand all candidate prefixes synchronously via batched tensor operations, explicit backtracking breaks this step-wise synchronization and is thus incompatible with existing decoding pipelines. Consequently, as shown in Figure~\ref{fig:explicit_mc}, explicit backtracking incurs $12.1\times$ and $10.4\times$ the inference latency of TIGER on MovieLens-1M and Amazon-Beauty, respectively, making it impractical for latency-sensitive recommender systems.

\end{itemize}

\bhead{Overview of BAD.}
To overcome the above challenges, we propose \textbf{BAD} (\underline{\textbf{B}}acktracking \underline{\textbf{A}}utoregressive \underline{\textbf{D}}ecoding), as illustrated in Figure~\ref{fig:overview}. In Section~\ref{subsec:learning_q}, we detail how BAD addresses the probability estimation challenge by attaching a lightweight backtracking head trained with $p$-aware reweighting to effectively learn the backtracking probabilities (Figure~\ref{fig:overview}(a)). In Section~\ref{subsec:implicit_backtracking}, we introduce implicit backtracking to eliminate the simulation overhead, which formulates the backtracking process at each step as a Markov chain and directly rewrites the decoding score using its closed-form stationary distribution without any stochastic simulation (Figure~\ref{fig:overview}(c)).

\subsection{Learning Backtracking Probabilities}
\label{subsec:learning_q}

To estimate the backtracking probability, BAD attaches a lightweight module, termed \textit{backtracking head}, to an already trained generative recommendation model. When training the backtracking head, we freeze the parameters $\theta$ of the generative model, so that the forward probability remains unchanged and BAD can serve as a plug-in for existing generative recommendation models.

\input{tables/dataset_statistics}

\bhead{Backtracking Head Architecture.}
At decoding step $t$, the backtracking head shares the final-layer hidden state $\mathbf{h}_t \in \mathbb{R}^d$ of the frozen decoder with the original prediction head, which already encodes rich contextual and user preference representations. However, since identifying erroneous branches differs fundamentally from forward token prediction, the backtracking head requires a sufficiently expressive transformation to adapt $\mathbf{h}_t$, and thus employs a two-layer MLP (see Appendix~\ref{app:mlp_layers} for more details) to compute the backtracking probabilities of all tokens in the vocabulary:
\begin{equation}
\mathbf{q}_t = \sigma\big(\mathbf{W}_2 \, \text{GELU}(\mathbf{W}_1 \mathbf{h}_t + \mathbf{b}_1) + \mathbf{b}_2\big),
\label{eq:backhead}
\end{equation}
where $\phi = \{\mathbf{W}_1, \mathbf{b}_1, \mathbf{W}_2, \mathbf{b}_2\}$ are learnable parameters with $\mathbf{W}_1 \in \mathbb{R}^{d_h \times d}$, $\mathbf{b}_1 \in \mathbb{R}^{d_h}$, $\mathbf{W}_2 \in \mathbb{R}^{|\mathcal{V}| \times d_h}$, and $\mathbf{b}_2 \in \mathbb{R}^{|\mathcal{V}|}$, $d_h$ is the intermediate dimension, and $\sigma(\cdot)$ is the element-wise sigmoid function. For each token $v \in \mathcal{C}(\mathbf{y}_{<t})$, the entry $q_\phi([\mathbf{y}_{<t}, v], \mathbf{X}) = [\mathbf{q}_t]_v$ is the probability of discarding $v$ and returning to the prefix $\mathbf{y}_{<t}$. 

The backtracking probability can be interpreted as the probability that a token is erroneous, \ie that it leads to a branch that does not reach the target item. Accordingly, an erroneous token should receive a high backtracking probability so that the decoding process tends to return to the prefix and select another token, whereas the target token should receive a low one. In this sense, the backtracking head acts as a binary classifier that identifies erroneous tokens.

\input{tables/main_results}

\bhead{Backtracking Head Training.}
Unlike the original prediction head trained via cross-entropy loss over the vocabulary, we train the backtracking head via a token-wise binary cross-entropy loss on both correct and erroneous tokens derived from the training set $\mathcal{D}$. Specifically, for each sample $(\mathbf{X}, \mathbf{y}^*) \in \mathcal{D}$ at decoding step $t$, given the prefix $\mathbf{y}^*_{<t}$, the target token $y^*_t$ is the correct token, whereas the remaining tokens $\mathcal{N}_t = \mathcal{C}(\mathbf{y}^*_{<t}) \setminus \{y^*_t\}$ are erroneous since they lead to branches that do not reach the target item. We therefore take $y^*_t$ as the positive token and the tokens in $\mathcal{N}_t$ as negative tokens.

However, negative tokens are not equally important, and the backtracking head should focus on those that the generative model is prone to select by mistake. In particular, a negative token with high forward probability is likely to be chosen during decoding, where failing to backtrack severely degrades recommendation quality. We therefore propose $p$-aware reweighting, which weights each negative token according to its forward probability:
\begin{equation}
u_v = \frac{p_v^\beta}{\sum_{w \in \mathcal{N}_t} p_w^\beta}, \quad v \in \mathcal{N}_t,
\label{eq:u_weights}
\end{equation}
where $p_v = p_\theta(v \mid \mathbf{y}^*_{<t}, \mathbf{X})$ is given by the frozen generative model, and $\beta \geq 0$ controls how strongly the weights concentrate on negative tokens with high forward probability. Since negative tokens with low forward probability may still be selected during decoding, we further mix $u_v$ with a uniform distribution using a coefficient $\lambda \in [0, 1]$:
\begin{equation}
\omega_v = \frac{1 - \lambda}{|\mathcal{N}_t|} + \lambda \, u_v, \quad v \in \mathcal{N}_t,
\label{eq:final_weights}
\end{equation}
where $\sum_{v \in \mathcal{N}_t} \omega_v = 1$. Finally, the backtracking head is trained over the training set with the following weighted token-wise binary cross-entropy loss:
\begin{equation}
\mathcal{L}_{\text{backtrack}} = \sum_{(\mathbf{X}, \mathbf{y}^*) \in \mathcal{D}} \sum_{t=1}^{T} \Big( -\log\big(1 - q_{y^*_t}\big) - \sum_{v \in \mathcal{N}_t} \omega_v \log q_v \Big),
\label{eq:back_loss}
\end{equation}
where $q_v = q_\phi([\mathbf{y}^*_{<t}, v], \mathbf{X})$ denotes the backtracking probability of token $v \in \mathcal{C}(\mathbf{y}^*_{<t})$. The first term pushes the positive token toward a low backtracking probability, whereas the second term pushes the negative tokens toward a high one. Since the weights of the negative tokens sum to one, the two terms contribute equally at each decoding step, which prevents the numerous negative tokens from dominating training. Under this $p$-aware reweighting scheme, the backtracking head is effectively guided to focus more on erroneous tokens with high forward probabilities.

\subsection{Implicit Backtracking for Inference}
\label{subsec:implicit_backtracking}

\bhead{Probabilistic Modeling of Backtracking.} 
To address the high inference latency of explicit backtracking, we propose implicit backtracking by modeling the stochastic trial-and-error process at each decoding step from a probabilistic perspective. Since the next state in the backtracking process depends only on the current state, its state transitions can be naturally formulated as a Markov chain~\cite{norris1998markov}, whose long-run behavior is characterized by its stationary distribution. This distribution admits a closed form, allowing implicit backtracking to evaluate tokens analytically and thereby avoid time-consuming explicit simulation.

Specifically, at decoding step $t$, this probabilistic model is defined over the parent state $\mathbf{y}_{<t}$ and its child states $\{[\mathbf{y}_{<t}, v] : v \in \mathcal{C}(\mathbf{y}_{<t})\}$. For brevity, we denote the parent state by $f$, the child state $[\mathbf{y}_{<t}, v]$ by $v$, and its forward and backtracking probabilities by $p_v$ and $q_v$, respectively. The transition probabilities are given by:
\begin{equation}
P(f \to v) = p_v, \quad P(v \to f) = q_v, \quad P(v \to v) = 1 - q_v.
\label{eq:transition}
\end{equation}
This chain has a unique stationary distribution $\boldsymbol{\pi}$, which admits the following closed form (see Appendix~\ref{app:stationary} for the derivation):
\begin{equation}
\pi_f = \frac{1}{Z}, \quad \pi_v = \frac{p_v / q_v}{Z}, \quad \text{where } Z = 1 + \sum_{w \in \mathcal{C}(\mathbf{y}_{<t})} \frac{p_w}{q_w}.
\label{eq:steady_state}
\end{equation}

\bhead{Backtracking-Aware Forward Probability.} 
Compared with the original forward probability $p_v$, which only accounts for selecting $v$, $\pi_v$ reflects the expected probability of landing on $v$ over infinitely many rounds of selection and backtracking. In practical implementation, this allows BAD to formulate a backtracking-aware forward probability by combining the forward and backtracking probabilities:
\begin{equation}
\tilde{p}(y_t \mid \mathbf{y}_{<t}, \mathbf{X}) = \pi_{y_t},
\label{eq:new_forward}
\end{equation}
which directly replaces $p_\theta$ in Eq.~\eqref{eq:autoregressive} during decoding and serves as an efficient surrogate for repetitive backtracking simulation. Intuitively, this backtracking-aware forward probability decreases monotonically with the backtracking probability: a token with a large backtracking probability is assigned a lower score, steering the decoding process away from tokens that are likely to lead to erroneous branches.

Implicit backtracking addresses both bottlenecks of explicit backtracking discussed in \S\ref{subsec:overview}. First, using the closed-form stationary distribution in Eq.~\eqref{eq:steady_state}, it computes the backtracking-aware forward probabilities directly in a single pass without sequential simulation. Second, because it only modifies the token scoring distribution without altering the underlying decoding paradigm, BAD remains fully compatible with existing decoding strategies, and can be integrated into various GR models and combined with existing decoding enhancement methods in a plug-and-play manner. Since the only additional cost is computing the backtracking probabilities with the lightweight backtracking head at each step, BAD incurs only marginal additional latency over TIGER, as shown in Figure~\ref{fig:explicit_mc}.

%% file: tables/dataset_statistics.tex
\begin{table}[t]
\centering
\caption{Statistics of the datasets.}
\label{tab:dataset_statistics}
\resizebox{\columnwidth}{!}{
\begin{tabular}{lccccc}
\toprule
\textbf{Dataset} & \textbf{\#Users} & \textbf{\#Items} & \textbf{\#Interactions} & \textbf{Density} \\
\midrule
\textbf{MovieLens-1M} & 6,040 & 3,416 & 999,611 & 4.84\% \\
\textbf{Amazon-Food} & 14,631 & 8,686 & 150,809 & 0.12\% \\
\textbf{Amazon-Toys} & 19,124 & 11,758 & 165,247 & 0.07\% \\
\textbf{Amazon-Beauty} & 22,332 & 12,086 & 198,215 & 0.07\% \\
\midrule
\textbf{Industrial} & 3,057,460 & 7,787,921 & 29,953,663 & $1.26\times10^{-6}$ \\
\bottomrule
\end{tabular}
}
\end{table}

%% file: tables/main_results.tex
\begin{table*}[t]
\centering
\caption{Overall performance comparison across different datasets and methods. The best results are highlighted in \textbf{bold}, and the second-best are \underline{underlined}. \textcolor{red}{\textbf{Imp\%}} denotes the relative improvement of BAD over the second-best result. The mark `*' suggests the improvement is statistically significant with $p < 0.05$.}
\label{tab:main_results}
\resizebox{\textwidth}{!}{
\begin{tabular}{l|cccc|cccc|cccc|cccc}
\toprule
\multirow{2}{*}{\textbf{Model}} & \multicolumn{4}{c|}{\textbf{MovieLens-1M}} & \multicolumn{4}{c|}{\textbf{Amazon-Food}} & \multicolumn{4}{c|}{\textbf{Amazon-Toys}} & \multicolumn{4}{c}{\textbf{Amazon-Beauty}} \\
\cmidrule(lr){2-5} \cmidrule(lr){6-9} \cmidrule(lr){10-13} \cmidrule(lr){14-17}
& H@5 & H@10 & N@5 & N@10 & H@5 & H@10 & N@5 & N@10 & H@5 & H@10 & N@5 & N@10 & H@5 & H@10 & N@5 & N@10 \\
\midrule
SASRec & .0634 & .1173 & .0366 & .0539 & .0372 & .0595 & .0215 & .0287 & .0338 & .0576 & .0179 & .0256 & .0277 & .0515 & .0150 & .0226 \\
Bert4Rec & .0794 & .1401 & .0472 & .0665 & .0320 & .0511 & .0204 & .0265 & .0344 & .0537 & .0212 & .0274 & .0356 & .0581 & .0216 & .0289 \\
HSTU & .0877 & .1385 & .0491 & .0654 & .0371 & .0628 & .0224 & .0306 & .0374 & .0579 & .0207 & .0273 & .0343 & .0551 & .0205 & .0271 \\
\midrule
TIGER & .0993 & .1584 & .0646 & .0837 & \underline{.0563} & .0839 & .0361 & .0450 & .0473 & .0738 & .0307 & .0392 & .0448 & .0674 & .0295 & .0368 \\
+D$^3$ & \underline{.1031} & \underline{.1617} & .0658 & .0845 & \underline{.0563} & \underline{.0860} & .0362 & .0458 & .0476 & \underline{.0746} & .0308 & .0395 & .0447 & \underline{.0683} & \underline{.0297} & \underline{.0373} \\
+D$^2$LR & .1000 & .1584 & .0637 & .0824 & .0519 & .0851 & .0356 & \underline{.0467} & .0442 & .0698 & .0278 & .0361 & .0443 & .0675 & .0288 & .0363 \\
+IGD & .1000 & .1588 & .0655 & .0846 & .0553 & .0858 & .0352 & .0450 & .0470 & .0736 & .0305 & .0391 & .0443 & .0678 & .0294 & .0370 \\
+PROMISE & .1002 & .1586 & .0636 & .0824 & .0551 & .0808 & .0355 & .0438 & \underline{.0483} & .0742 & \underline{.0315} & \underline{.0398} & .0442 & .0666 & \underline{.0297} & .0369 \\
+BEAR & .1023 & .1611 & \underline{.0663} & \underline{.0853} & .0558 & .0858 & .0358 & .0455 & \underline{.0483} & .0724 & .0309 & .0387 & \underline{.0449} & .0677 & .0288 & .0362 \\
+APAO & .0977 & .1588 & .0651 & .0848 & .0560 & .0858 & \underline{.0368} & .0464 & .0469 & .0744 & .0295 & .0384 & .0439 & .0675 & .0294 & .0370 \\
\textbf{+BAD} & \textbf{.1103} & \textbf{.1722} & \textbf{.0706} & \textbf{.0905} & \textbf{.0590} & \textbf{.0871} & \textbf{.0383} & \textbf{.0473} & \textbf{.0508} & \textbf{.0778} & \textbf{.0331} & \textbf{.0418} & \textbf{.0472} & \textbf{.0712} & \textbf{.0314} & \textbf{.0391} \\
\red{Imp\%} & \red{+6.98\%$^{*}$} & \red{+6.49\%$^{*}$} & \red{+6.49\%$^{*}$} & \red{+6.10\%$^{*}$} & \red{+4.80\%$^{*}$} & \red{+1.28\%$^{*}$} & \red{+4.08\%$^{*}$} & \red{+1.28\%$^{*}$} & \red{+5.18\%$^{*}$} & \red{+4.29\%$^{*}$} & \red{+5.08\%$^{*}$} & \red{+5.03\%$^{*}$} & \red{+5.12\%$^{*}$} & \red{+4.25\%$^{*}$} & \red{+5.72\%$^{*}$} & \red{+4.83\%$^{*}$} \\
\midrule
LETTER & .1159 & .1778 & .0755 & .0954 & .0541 & .0845 & .0353 & .0452 & .0472 & .0706 & .0312 & .0388 & .0490 & .0744 & .0326 & .0407 \\
+D$^3$ & .1157 & .1791 & .0755 & .0960 & .0541 & \underline{.0846} & .0353 & .0451 & .0475 & .0707 & .0313 & .0388 & .0499 & \underline{.0754} & .0330 & \underline{.0412} \\
+D$^2$LR & .1142 & .1803 & .0743 & .0954 & \underline{.0554} & \underline{.0846} & \underline{.0365} & \underline{.0459} & .0454 & .0709 & .0303 & .0385 & .0488 & .0718 & .0330 & .0404 \\
+IGD & .1147 & .1767 & .0741 & .0940 & .0531 & .0828 & .0344 & .0439 & .0472 & \underline{.0727} & .0309 & .0391 & .0488 & .0743 & .0325 & .0407 \\
+PROMISE & .1167 & \underline{.1831} & .0718 & .0932 & .0523 & .0815 & .0344 & .0438 & .0479 & .0716 & .0318 & \underline{.0395} & .0492 & .0742 & .0326 & .0406 \\
+BEAR & \underline{.1171} & .1768 & .0747 & .0939 & .0532 & .0832 & .0354 & .0451 & \underline{.0482} & .0726 & .0312 & .0391 & .0485 & .0734 & .0328 & .0408 \\
+APAO & .1161 & .1811 & \underline{.0761} & \underline{.0970} & .0541 & .0830 & .0356 & .0449 & .0478 & .0715 & \underline{.0319} & \underline{.0395} & \underline{.0507} & .0746 & \underline{.0331} & .0408 \\
\textbf{+BAD} & \textbf{.1235} & \textbf{.1858} & \textbf{.0813} & \textbf{.1014} & \textbf{.0571} & \textbf{.0867} & \textbf{.0378} & \textbf{.0474} & \textbf{.0496} & \textbf{.0737} & \textbf{.0333} & \textbf{.0410} & \textbf{.0527} & \textbf{.0791} & \textbf{.0356} & \textbf{.0442} \\
\red{Imp\%} & \red{+5.47\%$^{*}$} & \red{+1.47\%$^{*}$} & \red{+6.83\%$^{*}$} & \red{+4.54\%$^{*}$} & \red{+3.07\%$^{*}$} & \red{+2.48\%$^{*}$} & \red{+3.56\%$^{*}$} & \red{+3.27\%$^{*}$} & \red{+2.90\%$^{*}$} & \red{+1.38\%$^{*}$} & \red{+4.39\%$^{*}$} & \red{+3.80\%$^{*}$} & \red{+3.94\%$^{*}$} & \red{+4.91\%$^{*}$} & \red{+7.55\%$^{*}$} & \red{+7.28\%$^{*}$} \\
\midrule
CRAB & .1055 & .1573 & .0678 & .0845 & .0500 & .0791 & .0320 & .0414 & .0488 & \underline{.0758} & \underline{.0316} & \underline{.0402} & .0452 & .0689 & .0298 & .0374 \\
+D$^3$ & .1071 & .1594 & .0684 & .0852 & .0503 & .0797 & .0319 & .0414 & \underline{.0492} & .0756 & .0316 & .0401 & .0458 & .0701 & .0300 & \underline{.0379} \\
+D$^2$LR & .1003 & .1502 & .0655 & .0815 & .0501 & .0791 & .0324 & \underline{.0418} & .0452 & .0723 & .0290 & .0378 & .0453 & .0678 & \underline{.0301} & .0373 \\
+IGD & .1028 & .1579 & .0676 & .0855 & .0490 & .0774 & .0322 & .0413 & .0460 & .0738 & .0297 & .0388 & \underline{.0468} & .0698 & .0300 & .0374 \\
+PROMISE & .1068 & .1535 & .0684 & .0835 & .0511 & \underline{.0798} & .0321 & .0413 & .0477 & .0743 & .0313 & .0398 & .0450 & .0680 & \underline{.0301} & .0376 \\
+BEAR & \underline{.1081} & \underline{.1669} & \underline{.0714} & \underline{.0903} & \underline{.0512} & .0775 & \underline{.0326} & .0410 & .0440 & .0718 & .0287 & .0377 & .0458 & .0687 & \underline{.0301} & .0375 \\
+APAO & .1041 & .1606 & .0699 & .0882 & .0498 & .0781 & .0316 & .0407 & .0461 & .0733 & .0302 & .0390 & .0459 & \underline{.0709} & .0299 & \underline{.0379} \\
\textbf{+BAD} & \textbf{.1149} & \textbf{.1695} & \textbf{.0756} & \textbf{.0931} & \textbf{.0537} & \textbf{.0816} & \textbf{.0346} & \textbf{.0436} & \textbf{.0506} & \textbf{.0779} & \textbf{.0331} & \textbf{.0419} & \textbf{.0483} & \textbf{.0739} & \textbf{.0321} & \textbf{.0403} \\
\red{Imp\%} & \red{+6.29\%$^{*}$} & \red{+1.56\%$^{*}$} & \red{+5.88\%$^{*}$} & \red{+3.10\%$^{*}$} & \red{+4.88\%$^{*}$} & \red{+2.26\%$^{*}$} & \red{+6.13\%$^{*}$} & \red{+4.31\%$^{*}$} & \red{+2.85\%$^{*}$} & \red{+2.77\%$^{*}$} & \red{+4.75\%$^{*}$} & \red{+4.23\%$^{*}$} & \red{+3.21\%$^{*}$} & \red{+4.23\%$^{*}$} & \red{+6.64\%$^{*}$} & \red{+6.33\%$^{*}$} \\
\bottomrule
\end{tabular}
}
\end{table*}

%% file: sections/experiment.tex
\section{Experiments}



\subsection{Experimental Setup}

\bhead{Datasets.}
We conduct experiments on four real-world datasets that are widely used in prior work on generative recommendation~\cite{xu2026trie, fu2026differentiable}: \textbf{MovieLens-1M}~\cite{harper2015movielens}, a movie rating dataset collected from the MovieLens platform, and \textbf{Amazon-Food}, \textbf{Amazon-Toys}, and \textbf{Amazon-Beauty}~\cite{mcauley2013amateurs}, which contain user ratings on products from the corresponding categories of the Amazon e-commerce platform. For fair comparisons, we closely follow the setting of previous work~\cite{rajput2023recommender, wang2024learnable}, adopting a standard 5-core setting where users and items with fewer than 5 interactions are filtered out, and retaining the most recent 20 interactions for each user. We employ the leave-one-out strategy for data splitting, where the most recent item of each user is used for testing, the second most recent item for validation, and the remaining items for training. Detailed statistics of the datasets are summarized in Table~\ref{tab:dataset_statistics}.

\bhead{Baselines.}
We compare BAD against three categories of baselines, with detailed descriptions provided in Appendix~\ref{app:baselines}:
(1) \textit{Traditional Sequential Recommendation Models}: We include three representative traditional models, namely \textbf{SASRec}~\cite{kang2018self}, \textbf{Bert4Rec}~\cite{sun2019bert4rec}, and \textbf{HSTU}~\cite{zhai2024actions}.
(2) \textit{Generative Recommendation Backbones}: To demonstrate the generalizability of BAD, we integrate it into three representative GR models, which also serve as base baselines: \textbf{TIGER}~\cite{rajput2023recommender}, \textbf{LETTER}~\cite{wang2024learnable}, and \textbf{CRAB}~\cite{fan2026crab}.
(3) \textit{Decoding Enhancement Methods}: We compare against six recent methods that enhance the decoding of GR models through training objectives or inference-time scoring: \textbf{D$^3$}~\cite{bao2024decoding}, \textbf{D$^2$LR}~\cite{lu2025dual}, \textbf{IGD}~\cite{lin2026igd}, \textbf{PROMISE}~\cite{guo2026promise}, \textbf{BEAR}~\cite{yang2026bear}, and \textbf{APAO}~\cite{yu2026apao}.

\bhead{Implementation Details and Evaluation Metrics.}
For all generative models, we use Sentence-T5-base~\cite{ni2022sentence} to extract text features from item textual attributes (\eg titles, categories, and descriptions), producing 768-dimensional semantic embeddings that are then tokenized into 4-token SIDs. The generative backbone adopts a 4-layer T5 architecture~\cite{raffel2020exploring}. To train the generative backbones, we use the AdamW optimizer~\cite{loshchilov2017decoupled} with a learning rate selected from \{1e-3, 2e-3, 3e-3, 4e-3\}, weight decay from \{0.1, 0.2, 0.3, 0.4\}, and a batch size of 1024. With the pretrained generative backbone frozen, we implement our backtracking head as a two-layer MLP with an intermediate dimension of 256, and train it using the AdamW optimizer with a learning rate from \{1e-4, 5e-4, 1e-3\} and a batch size of 512. The hyperparameters $\beta$ and $\lambda$ in $p$-aware reweighting are tuned within $[0.5, 2.0]$ and $[0.7, 0.95]$, respectively, based on validation performance. During inference, we apply constrained beam search with a beam size of $B=10$ for the public datasets and $B=200$ for the industrial setting, restricting token expansion to valid continuations on the item prefix tree to guarantee valid item generation. For all baselines, we closely follow their official implementations and recommended hyperparameter settings. All experiments are conducted on 8$\times$ NVIDIA GeForce RTX 4090 GPUs. To evaluate recommendation performance, we adopt Hit@$K$ and NDCG@$K$ ($K \in \{5, 10\}$) for the public datasets, and Recall@$K$ ($K \in \{100, 200\}$) for the industrial dataset.

\subsection{Experimental Results}
We evaluate BAD through comparisons with state-of-the-art baselines, early-stage prefix accuracy evaluation, and complementarity analysis with existing decoding enhancement methods. We further conduct ablation studies, efficiency and hyperparameter sensitivity analyses, and industrial evaluations with both offline experiments and online A/B tests.
\input{tables/correct_prefix}

\input{tables/method_complementarity}
\bhead{Main Performance Comparison.}
Table~\ref{tab:main_results} summarizes the overall recommendation performance of BAD compared with three categories of baselines across four datasets. First, generative recommendation backbones generally outperform traditional sequential recommendation models, validating the advantage of decomposing item prediction into coarse-to-fine token generation. Second, when integrated into the three representative GR backbones, BAD consistently outperforms both the base backbones and all six state-of-the-art decoding enhancement baselines across all datasets and evaluation metrics. Specifically, BAD achieves an average improvement of 4.44\% over the best-performing baselines, demonstrating both its superior effectiveness and strong generalizability across diverse GR architectures.

\bhead{Mitigating Early Decoding Errors.}
As illustrated in Figure~\ref{fig:intro}, a major bottleneck of standard forward-only decoding is that early mistakes immediately steer generation into irreversible erroneous branches. To verify whether BAD alleviates this issue, we evaluate the early-stage prefix accuracy, measured by the proportion of test samples where the first two generated tokens match the ground-truth SID prefix. As shown in Table~\ref{tab:correct_prefix}, BAD consistently and substantially improves the two-token prefix accuracy across all four datasets.  This confirms that by penalizing high-forward-probability erroneous tokens via the learned backtracking probabilities, BAD effectively steers the decoding process away from wrong branches at early steps, thereby laying a solid foundation for retrieving the target item.

\bhead{Complementarity Analysis.}
Furthermore, BAD is orthogonal to training-based decoding enhancement methods (\eg BEAR~\cite{yang2026bear} and APAO~\cite{yu2026apao}) that refine the backbone's forward probabilities via specialized training objectives. Because BAD freezes the backbone parameters and formulates a backtracking-aware forward probability by plugging in a lightweight backtracking head, it can be seamlessly combined with these methods to further calibrate their token decisions during inference. To verify this complementarity, we integrate BAD with BEAR and APAO. As shown in Table~\ref{tab:method_complementarity}, incorporating BAD yields consistent and notable gains in both Hit@10 and NDCG@10 for BEAR and APAO across all four datasets, demonstrating its versatility as a plug-and-play module.

\input{tables/ablation_results}

\bhead{Ablation Study.}
Table~\ref{tab:ablation_results} presents the ablation results of BAD's key designs on TIGER across all four datasets. We compare BAD with three variants: \textbf{w/ $q=1-p$} replaces the learned backtracking head with the heuristic $q_v = 1 - p_v$; \textbf{w/o $p$-aware} sets $\lambda=0$ in Eq.~\eqref{eq:final_weights}, so that all negative tokens are weighted uniformly; \textbf{w/ Joint Training} trains the generative model and the backtracking head simultaneously from scratch, whereas BAD attaches the backtracking head to an already trained generative model and trains only the backtracking head with the generative model frozen. The results reveal the following three observations: 
\begin{itemize}[leftmargin=*, labelindent=0pt, labelsep=0.5em, topsep=2pt, itemsep=2pt, parsep=0pt, partopsep=0pt]
\item \emph{The backtracking probability must be learned rather than derived from the forward probability.} w/ $q=1-p$ falls below TIGER on most metrics, since it does not learn the discrepancy between $p$ and $q$: a token with high forward probability is not necessarily correct. Moreover, under $q_v = 1 - p_v$, the backtracking-aware forward probability in Eq.~\eqref{eq:steady_state} amplifies high-forward-probability tokens, so erroneous tokens that the backbone is confident about receive even larger scores, making the scoring distribution more extreme instead of correcting such mistakes.

\item \emph{Backtracking is effective on its own, and $p$-aware reweighting further amplifies its benefit.} Even with uniform weighting, w/o $p$-aware outperforms TIGER on most metrics, indicating that the backtracking mechanism alone already improves recommendation performance. Meanwhile, BAD consistently outperforms w/o $p$-aware across all datasets and metrics. Uniform weighting dilutes the training signal with numerous negative tokens of low forward probabilities, which are rarely selected during decoding. In contrast, $p$-aware reweighting emphasizes negative tokens with high forward probabilities, which are most likely to be selected by mistake, so that the backtracking head learns to backtrack from them.

\item \emph{Training the backtracking head on a well-trained generative model is essential.} w/ Joint Training falls below TIGER on most metrics, demonstrating the importance of training the backtracking head on a well-trained and frozen generative model. Under joint training, the forward probabilities are inaccurate in early training and keep changing afterwards. As a result, the $p$-aware weights computed from them are unreliable, and the backtracking head has to fit backtracking probabilities for a constantly shifting generative model. By contrast, BAD trains the backtracking head on a well-trained and frozen generative model, which provides stable forward probabilities and hidden states for learning backtracking probabilities.
\end{itemize}

\begin{figure}[t]
\centering
\includegraphics[width=\columnwidth]{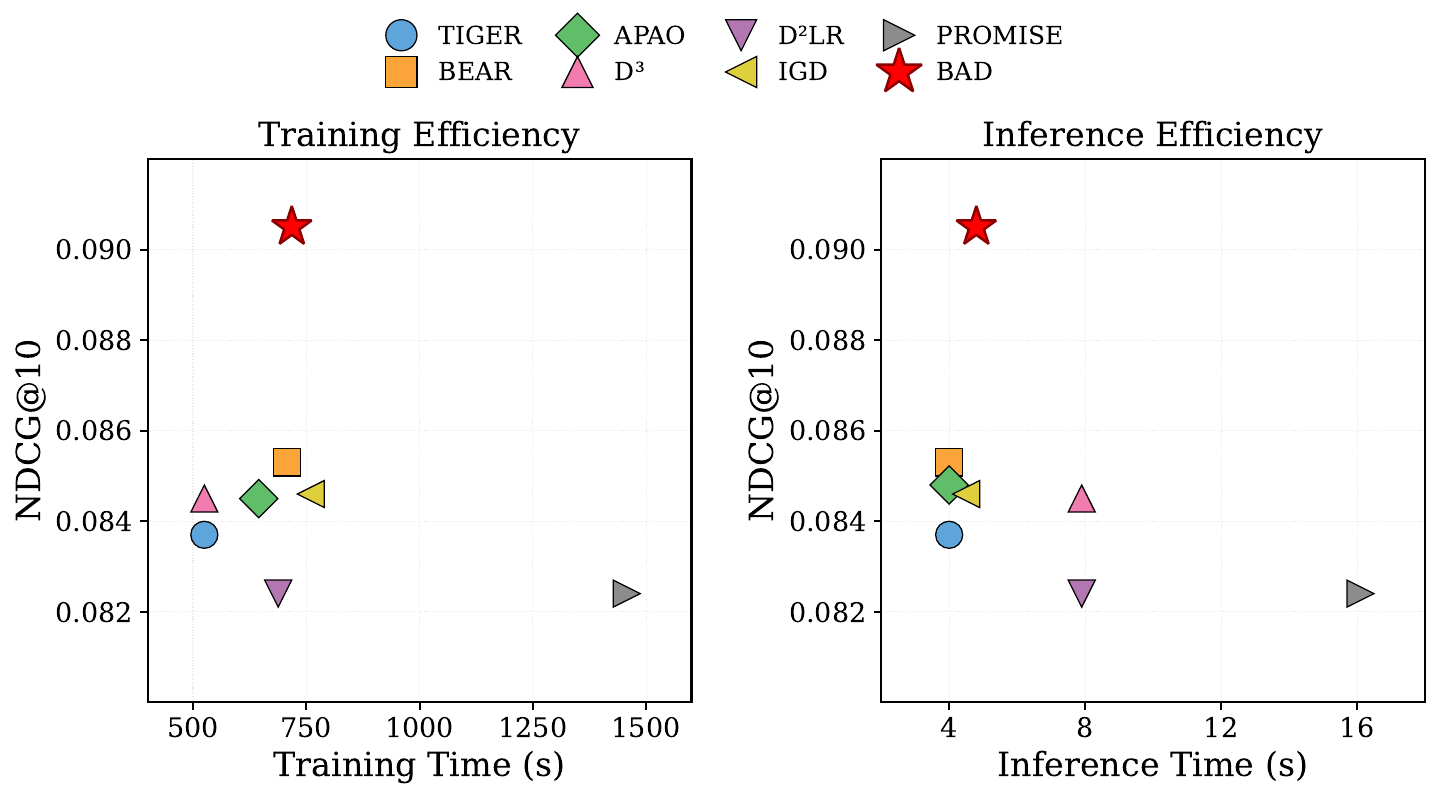}
\caption{Training and inference efficiency comparison on MovieLens-1M with the TIGER backbone. Each point indicates a method's recommendation performance and corresponding training or inference time.}
\label{fig:efficiency_comparison}
\end{figure}

\bhead{Efficiency Analysis.}
In Figure~\ref{fig:efficiency_comparison}, we compare the training and inference efficiency of BAD with the decoding enhancement baselines on MovieLens-1M. Regarding training efficiency, besides the pretrained generative backbone, BAD only trains a lightweight backtracking head with the backbone parameters frozen, which introduces limited extra training time. In contrast, BEAR~\cite{yang2026bear}, APAO~\cite{yu2026apao}, and IGD~\cite{lin2026igd} modify the backbone training objective with additional regularization or reweighting terms, which slows down convergence and requires more training epochs, while PROMISE~\cite{guo2026promise} samples a large number of negative paths to train its process reward model, leading to the highest training cost. Regarding inference efficiency, benefited from implicit backtracking, BAD requires neither additional pre-computation nor explicit simulation; its only extra cost is computing the backtracking probabilities via the lightweight backtracking head at each decoding step. In contrast, D$^3$~\cite{bao2024decoding} and D$^2$LR~\cite{lu2025dual} require pre-processing a prefix tree for each user during inference, and PROMISE~\cite{guo2026promise} scores every intermediate decoding path with its process reward model, resulting in the highest inference latency. In summary, BAD achieves superior recommendation performance while incurring only marginal computational overhead, demonstrating strong practical value for real-world deployment.

\begin{figure}[t]
\centering
\includegraphics[width=\columnwidth]{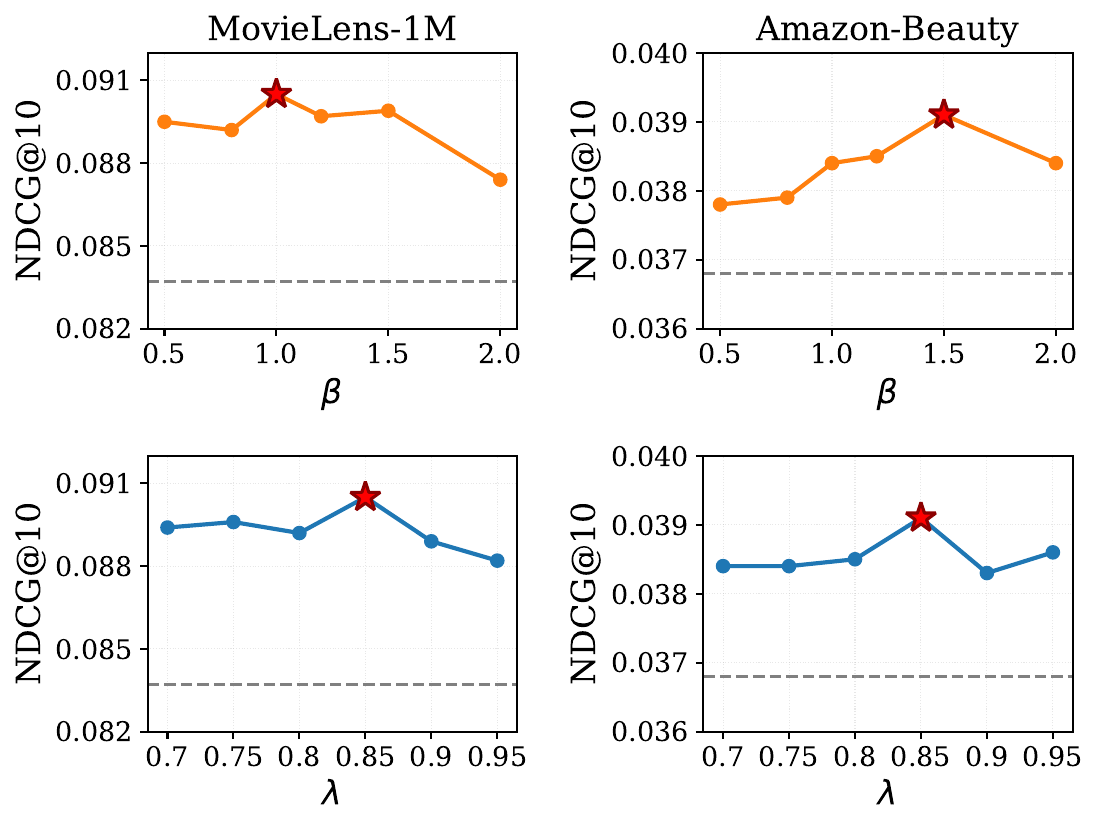}
\caption{Sensitivity analysis of the hyperparameters $\beta$ (\textcolor[HTML]{FF7F0E}{orange}) and $\lambda$ (\textcolor[HTML]{1F77B4}{blue}) of BAD on the TIGER backbone. The best result is highlighted with a star, and the baseline result is indicated with a dashed line.}
\label{fig:hyperparameter_sensitivity}
\end{figure}

\bhead{Hyperparameter Sensitivity.}
In Figure~\ref{fig:hyperparameter_sensitivity}, we conduct a sensitivity analysis of the hyperparameters $\beta$ and $\lambda$ of BAD based on TIGER. As illustrated, the performance for both $\beta$ and $\lambda$ exhibits a clear peak. Specifically, $\beta$ controls how strongly the weights concentrate on negative tokens with high forward probabilities in $p$-aware reweighting. When $\beta$ is too small, the weights become nearly uniform, diminishing the benefit of $p$-aware reweighting. Conversely, an excessively large $\beta$ over-concentrates on a few negative tokens with very high forward probabilities, neglecting those with moderate forward probabilities that still compete with the positive token during decoding. For the coefficient $\lambda$, it balances between uniform weighting and $p$-aware reweighting. When $\lambda$ is too small, BAD degenerates toward uniform weighting, losing the advantage of placing greater emphasis on competitive negative tokens. On the other hand, an overly large $\lambda$ assigns extremely small weights to negative tokens with low forward probabilities, preventing the backtracking head from adequately learning backtracking probabilities for these tokens, which may still be selected during decoding. In addition, we observe that BAD is relatively robust to hyperparameter variations within a reasonable range and consistently outperforms the TIGER baseline across all configurations, which is beneficial for practical applications.

\bhead{Industrial Experiments.}
We additionally evaluate BAD on a large-scale industrial dataset, whose statistics are also included in Table~\ref{tab:dataset_statistics}. As shown in Table~\ref{tab:industrial_results}, integrating BAD with TIGER improves both Recall@100 and Recall@200, demonstrating the effectiveness of BAD in large-scale industrial recommendation scenarios. To further validate our approach, we conducted an online A/B test on our production advertising recommendation platform from September 16 to 20, 2026. The existing production system served as the control, while the proposed method BAD was deployed to the treatment group. Each group comprised 10\% of eligible users, randomly sampled. Compared with the control, BAD improved advertising revenue (REV), click-through rate (CTR), and gross merchandise volume (GMV) by 1.26\%, 1.03\%, and 0.42\%, respectively. All three uplifts were statistically significant under a two-sided test ($p < 0.05$).

\input{tables/industrial_results}

%% file: tables/correct_prefix.tex
\begin{table}[t]
\centering
\caption{Accuracy of matching the ground-truth SID prefix with the first two generated tokens.}
\label{tab:correct_prefix}
\small
\setlength{\tabcolsep}{6pt}
\begin{tabular}{lcccc}
\toprule
\textbf{Method} & \textbf{ML-1M} & \textbf{Food} & \textbf{Toys} & \textbf{Beauty} \\
\midrule
TIGER & 16.44\% & 11.24\% & 11.18\% & 9.54\% \\
\textbf{+BAD} & \textbf{18.06\%} & \textbf{11.80\%} & \textbf{11.75\%} & \textbf{10.00\%} \\
\red{Imp\%} & \red{+9.85\%} & \red{+4.98\%} & \red{+5.10\%} & \red{+4.82\%} \\
\bottomrule
\end{tabular}
\end{table}

%% file: tables/method_complementarity.tex
\begin{table}[t]
\centering
\caption{Performance of BAD when integrated with representative decoding enhancement methods on the TIGER backbone. Results after incorporating BAD are highlighted in \textbf{bold}.}
\label{tab:method_complementarity}
\small
\setlength{\tabcolsep}{4pt}
\renewcommand{\arraystretch}{0.95}
\begin{tabular}{llcc}
\toprule
\textbf{Dataset} & \textbf{Method} & \textbf{H@10} & \textbf{N@10} \\
\midrule
\multirow{4}{*}{\textbf{MovieLens-1M}}
& BEAR & .1611 & .0853 \\
& \textbf{BEAR w/ BAD} & \textbf{.1710} & \textbf{.0894} \\
& APAO & .1588 & .0848 \\
& \textbf{APAO w/ BAD} & \textbf{.1637} & \textbf{.0876} \\
\midrule
\multirow{4}{*}{\textbf{Amazon-Food}}
& BEAR & .0858 & .0455 \\
& \textbf{BEAR w/ BAD} & \textbf{.0902} & \textbf{.0484} \\
& APAO & .0858 & .0464 \\
& \textbf{APAO w/ BAD} & \textbf{.0884} & \textbf{.0470} \\
\midrule
\multirow{4}{*}{\textbf{Amazon-Toys}}
& BEAR & .0724 & .0387 \\
& \textbf{BEAR w/ BAD} & \textbf{.0731} & \textbf{.0400} \\
& APAO & .0744 & .0384 \\
& \textbf{APAO w/ BAD} & \textbf{.0769} & \textbf{.0401} \\
\midrule
\multirow{4}{*}{\textbf{Amazon-Beauty}}
& BEAR & .0677 & .0362 \\
& \textbf{BEAR w/ BAD} & \textbf{.0699} & \textbf{.0379} \\
& APAO & .0675 & .0370 \\
& \textbf{APAO w/ BAD} & \textbf{.0716} & \textbf{.0393} \\
\bottomrule
\end{tabular}
\end{table}

%% file: tables/ablation_results.tex
\begin{table*}[t]
\centering
\caption{Ablation study on four datasets based on TIGER.}
\label{tab:ablation_results}
\resizebox{\textwidth}{!}{
\begin{tabular}{l|cccc|cccc|cccc|cccc}
\toprule
\multirow{2}{*}{\textbf{Variant}} & \multicolumn{4}{c|}{\textbf{MovieLens-1M}} & \multicolumn{4}{c|}{\textbf{Amazon-Food}} & \multicolumn{4}{c|}{\textbf{Amazon-Toys}} & \multicolumn{4}{c}{\textbf{Amazon-Beauty}} \\
\cmidrule(lr){2-5} \cmidrule(lr){6-9} \cmidrule(lr){10-13} \cmidrule(lr){14-17}
& H@5 & H@10 & N@5 & N@10 & H@5 & H@10 & N@5 & N@10 & H@5 & H@10 & N@5 & N@10 & H@5 & H@10 & N@5 & N@10 \\
\midrule
TIGER & .0993 & .1584 & .0646 & .0837 & .0563 & .0839 & .0361 & .0450 & .0473 & .0738 & .0307 & .0392 & .0448 & .0674 & .0295 & .0368 \\
w/ $q=1-p$ & .0993 & .1596 & .0643 & .0837 & .0554 & .0821 & .0352 & .0438 & .0459 & .0715 & .0300 & .0382 & .0443 & .0670 & .0295 & .0368 \\
w/o $p$-aware & .1023 & .1651 & .0654 & .0857 & .0579 & .0854 & .0371 & .0459 & .0484 & .0756 & .0312 & .0400 & .0446 & .0684 & .0294 & .0371 \\
w/ Joint Training & .1021 & .1561 & .0667 & .0841 & .0471 & .0765 & .0306 & .0401 & .0439 & .0688 & .0285 & .0365 & .0437 & .0662 & .0288 & .0361 \\
\textbf{BAD} & \textbf{.1103} & \textbf{.1722} & \textbf{.0706} & \textbf{.0905} & \textbf{.0590} & \textbf{.0871} & \textbf{.0383} & \textbf{.0473} & \textbf{.0508} & \textbf{.0778} & \textbf{.0331} & \textbf{.0418} & \textbf{.0472} & \textbf{.0712} & \textbf{.0314} & \textbf{.0391} \\
\bottomrule
\end{tabular}
}
\end{table*}

%% file: tables/industrial_results.tex
\begin{table}[t]
\centering
\caption{Offline results on the industrial dataset.}
\label{tab:industrial_results}
\small
\setlength{\tabcolsep}{8pt}
\begin{tabular}{lcc}
\toprule
\textbf{Method} & \textbf{Recall@100} & \textbf{Recall@200} \\
\midrule
TIGER & 41.32\% & 44.76\% \\
\textbf{+BAD} & \textbf{41.88\%} & \textbf{45.29\%} \\
\bottomrule
\end{tabular}
\end{table}

%% file: sections/related-work.tex
\section{Related Work}

\bhead{Sequential Recommendation.}
Sequential recommendation predicts the next item of interest by modeling users' historical interaction sequences~\cite{wang2019sequential}. Early deep learning approaches explored diverse neural architectures to capture sequential dependencies, including RNNs~\cite{tan2016improved}, CNNs~\cite{tang2018personalized}, and self-attention mechanisms~\cite{kang2018self, sun2019bert4rec}. Recent advances have further enhanced sequence representation by modeling multi-behavior dynamics~\cite{yuan2022multi, he2022flag}, integrating item side information~\cite{zhang2019feature, zhou2020s3, xie2022decoupled}, and designing scalable architectures for large-scale industrial scenarios~\cite{zhai2024actions, zhang2024wukong, zhu2025rankmixer}.

\bhead{Generative Recommendation.}
Unlike traditional recommendation methods~\cite{kang2018self, wang2019neural, he2020lightgcn}, generative recommendation (GR) reformulates recommendation as a sequence-to-sequence generation task~\cite{deldjoo2024review, rajput2023recommender, wang2024learnable}, unifying the conventional multi-stage cascade pipeline~\cite{covington2016deep} into a single end-to-end generative model. Generally, GR consists of two core stages: item tokenization and autoregressive generation. Research on item tokenization explores both rule-based~\cite{hua2023index} and learning-based indexing~\cite{lee2022autoregressive, zhu2025addressing, chen2025onesearch, luo2025qarm}, where residual quantization-based methods occupy a dominant position~\cite{rajput2023recommender, deng2025onerec}. Tokenization quality has been further improved by incorporating richer input signals~\cite{liu2026mmgrec, wang2024learnable, ye2025dual, wei2025cofirec}, designing recommendation-oriented objectives~\cite{zhu2024cost, liu2025generative, fu2026differentiable}, and mitigating popularity bias~\cite{fan2026crab, yin2026echoes}. The second direction focuses on the autoregressive generation stage, where the model predicts the identifier of the next item token by token conditioned on the user's interaction history. Existing studies along this line mainly improve the generation process by incorporating the hierarchical tree structures of semantic IDs~\cite{xu2026trie} or optimizing inference efficiency~\cite{lin2025efficient, yang2025earn}.

Despite these advances, existing GR models predominantly rely on standard forward-only decoding, where token selection is strictly conditioned on the previously generated prefix without allowing backtracking. Consequently, once an incorrect token is selected, the generation is irreversibly steered into a wrong branch, rendering the target item permanently unreachable. To break this irreversibility, our proposed BAD introduces a lightweight backtracking mechanism to double-check candidate tokens, formulating a backtracking-aware forward probability via implicit backtracking to effectively steer decoding away from high-forward-probability erroneous branches.

\bhead{Decoding Enhancement Methods for GR.}
To improve the decoding quality of generative recommendation, recent studies have proposed various decoding enhancement strategies, which can be broadly categorized into two lines. The first line focuses on training-stage optimization by introducing auxiliary regularizers or modifying the training objective to refine the backbone's forward probabilities~\cite{yang2026bear, yu2026apao}. The second line intervenes during inference by either calibrating token scores with collaborative priors and information gain~\cite{bao2024decoding, lu2025dual, lin2026igd}, or pruning candidate paths via a process reward model~\cite{guo2026promise}.

Unlike the aforementioned methods, BAD freezes the backbone and introduces a lightweight backtracking mechanism to refine the decoding process. Notably, because BAD operates as a plug-and-play module, it is orthogonal to training-based enhancement methods and can be seamlessly integrated with them to further improve recommendation performance, as shown in Table~\ref{tab:method_complementarity}.

%% file: sections/conclusion.tex
\section{Conclusion}
In this work, we identify a fundamental limitation of standard autoregressive decoding in generative recommendation, where strictly prefix-conditioned forward generation prohibits recovery from wrong branches and renders the target item permanently unreachable once an early error occurs. To break this irreversibility, we propose BAD, a plug-and-play and inference-efficient backtracking decoding framework. Specifically, BAD freezes the generative backbone and attaches a lightweight backtracking head with $p$-aware reweighting to accurately estimate backtracking probabilities for high-forward-probability erroneous tokens. Furthermore, BAD introduces implicit backtracking by formulating a backtracking-aware forward probability from the closed-form stationary distribution of a Markov chain, thereby avoiding costly explicit simulation while remaining fully compatible with standard decoding strategies. Extensive offline experiments across four datasets and three GR backbones verify the superiority of BAD and its complementarity with existing decoding enhancement methods, while online A/B tests on a large-scale industrial advertising platform confirm significant gains in key business metrics. Future work could extend BAD to multi-step backtracking, enabling the decoder to reconsider and rectify earlier token decisions.

%% file: sections/appendix.tex
\section{Derivation of the Stationary Distribution}
\label{app:stationary}

We derive the stationary distribution of the Markov chain defined in Eq.~\eqref{eq:transition}. Let $\mathcal{C}(\mathbf{y}_{<t}) = \{v_1, \ldots, v_n\}$. Ordering the states as $(f, v_1, \ldots, v_n)$, the transition matrix is
\begin{equation}
\mathbf{P} =
\begin{pmatrix}
0 & p_{v_1} & p_{v_2} & \cdots & p_{v_n} \\
q_{v_1} & 1 - q_{v_1} & 0 & \cdots & 0 \\
q_{v_2} & 0 & 1 - q_{v_2} & \cdots & 0 \\
\vdots & \vdots & \vdots & \ddots & \vdots \\
q_{v_n} & 0 & 0 & \cdots & 1 - q_{v_n}
\end{pmatrix}.
\label{eq:transition_matrix}
\end{equation}
The stationary distribution $\boldsymbol{\pi} = (\pi_f, \pi_{v_1}, \ldots, \pi_{v_n})^\top$ satisfies $\boldsymbol{\pi}^\top \mathbf{P} = \boldsymbol{\pi}^\top$. Expanding this equation for the child states and the parent state gives
\begin{equation}
\pi_v = \pi_f \, p_v + \pi_v (1 - q_v), \quad v \in \mathcal{C}(\mathbf{y}_{<t}),
\label{eq:balance_child}
\end{equation}
\begin{equation}
\pi_f = \sum_{v \in \mathcal{C}(\mathbf{y}_{<t})} \pi_v \, q_v.
\label{eq:balance_parent}
\end{equation}
Rearranging Eq.~\eqref{eq:balance_child} gives
\begin{equation}
\pi_v = \pi_f \frac{p_v}{q_v}.
\label{eq:pi_v_relation}
\end{equation}
Substituting Eq.~\eqref{eq:pi_v_relation} into the normalization condition $\pi_f + \sum_{v} \pi_v = 1$ yields
\begin{equation*}
\pi_f \Big( 1 + \sum_{w \in \mathcal{C}(\mathbf{y}_{<t})} \frac{p_w}{q_w} \Big) = 1,
\end{equation*}
and thus $\pi_f = 1/Z$ with $Z = 1 + \sum_{w} p_w / q_w$. Combining it with Eq.~\eqref{eq:pi_v_relation} gives $\pi_v = (p_v / q_v)/Z$, which is exactly Eq.~\eqref{eq:steady_state}. Moreover, Eq.~\eqref{eq:balance_parent} is also satisfied, since $\sum_{v} \pi_v q_v = \pi_f \sum_{v} p_v = \pi_f$.

\section{Design Rationality of Backtracking Head}
\label{app:mlp_layers}

\begin{figure}[t]
\centering
\includegraphics[width=\columnwidth]{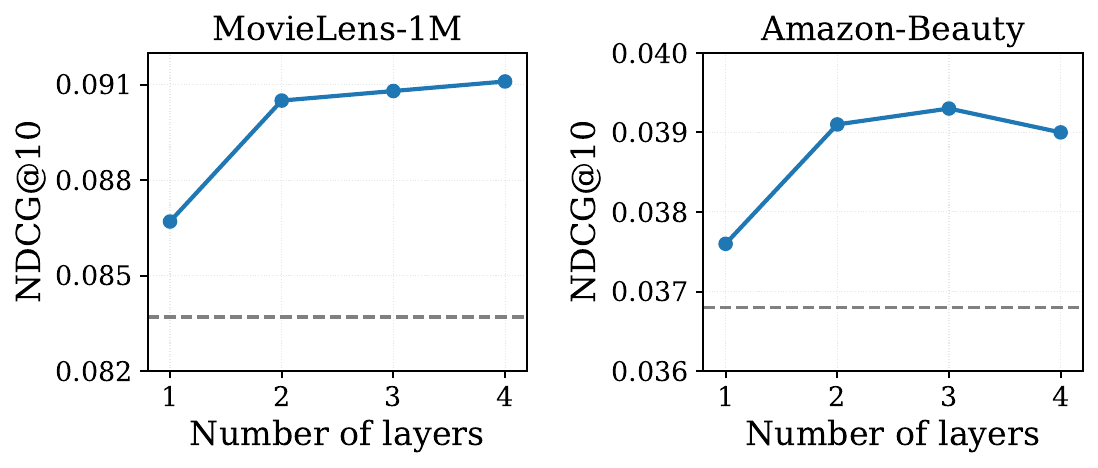}
\caption{Effect of the number of layers in the backtracking head on the TIGER backbone. The TIGER baseline is indicated with a dashed line.}
\label{fig:mlp_layers}
\end{figure}

Figure~\ref{fig:mlp_layers} compares backtracking heads with one to four layers on TIGER, where the one-layer head reduces to a linear projection followed by the sigmoid function. Without a hidden nonlinear transformation, the one-layer head struggles to adapt the hidden representation from forward token prediction to erroneous-token identification, yielding only limited improvements. Introducing the second layer improves performance on both datasets, whereas stacking more layers brings little additional gain and even slightly degrades performance on Amazon-Beauty, since the hidden state of the frozen decoder is already sufficiently informative for this binary discrimination task. Deeper heads also add parameters and per-step inference overhead. We therefore adopt the two-layer design, which balances expressiveness and efficiency.

\section{Detailed Description of Baseline Methods}
\label{app:baselines}

\bhead{Traditional Sequential Recommendation Models.}
We include three representative traditional sequential recommendation models: \textbf{SASRec}~\cite{kang2018self} (ICDM'18) adopts a Transformer-based self-attention architecture with causal masking to capture sequential patterns; \textbf{Bert4Rec}~\cite{sun2019bert4rec} (CIKM'19) leverages bidirectional self-attention with masked item prediction; \textbf{HSTU}~\cite{zhai2024actions} (ICML'24) proposes a high-performance temporal unit that utilizes an enhanced attention mechanism.

\bhead{Generative Recommendation Models.}
To demonstrate the generalizability of BAD, we integrate it into three representative generative recommendation models, which also serve as baselines: \textbf{TIGER}~\cite{rajput2023recommender} (NeurIPS'23) employs RQ-VAE to quantize item text embeddings into semantic IDs for autoregressive generation; \textbf{LETTER}~\cite{wang2024learnable} (CIKM'24) builds upon TIGER by injecting collaborative signals and diversity regularization into the RQ-VAE training process; \textbf{CRAB}~\cite{fan2026crab} (Arxiv'26) addresses popularity bias through a post-hoc debiasing strategy that rebalances semantic token frequencies while preserving the hierarchical codebook structure.

\bhead{Decoding Enhancement Methods.}
We compare against six recent methods that enhance the decoding of generative recommendation models through training objectives or inference-time scoring: \textbf{D$^3$}~\cite{bao2024decoding} (EMNLP'24) injects collaborative filtering priors from a discriminative model during inference to mitigate homogeneity in beam search results; \textbf{D$^2$LR}~\cite{lu2025dual} (SIGIR'25) applies inverse propensity scoring during training to debias popularity effects in token-level predictions; \textbf{IGD}~\cite{lin2026igd} (NeurIPS'26) reweights tokens based on information gain to reduce the influence of low-decisiveness tokens during both training and inference; \textbf{PROMISE}~\cite{guo2026promise} (Recsys'26) trains a path-level process reward model to score intermediate decoding paths, and retains the top-$K$ paths among an expanded candidate set at each decoding step; \textbf{BEAR}~\cite{yang2026bear} (SIGIR'26) introduces a ranking regularization term to encourage correct tokens to appear within the top-$K$ positions at each decoding step; \textbf{APAO}~\cite{yu2026apao} (KDD'26) employs adaptive prefix-aware optimization that dynamically weights prefix losses based on their difficulty during training.